\documentclass[onecolumn, draftclsnofoot, 11pt]{IEEEtran}

\usepackage{epsfig}
\usepackage{graphicx}
\usepackage{mathtools}
\usepackage{amsmath, amsthm, amsfonts}
\usepackage{amssymb, bbm}
\usepackage{booktabs}
\usepackage{cite}
\usepackage{dsfont}
\usepackage{graphics}
\usepackage{xcolor}
\usepackage{enumitem}
\usepackage{clipboard} \newclipboard{myclipboard}
\usepackage{tikz, tikz-cd}

\newcommand{\Xc}	{\mathcal{X}}
\newcommand{\Yc}	{\mathcal{Y}}
\newcommand{\RR}	{\mathbb{R}}
\newcommand{\Pe}	{P_{\!\rm{e}}}
\newcommand{\Pc}	{P_{\!\rm{c}}}
\newcommand{\Cn} 	{\mathcal{C}_n}
\newcommand{\W}	 	{W}
\newcommand{\Wn} 	{\W^n}
\newcommand{\WW} 	{\boldsymbol{\W}}
\newcommand{\q}	 	{q}
\newcommand{\qn} 	{\q^{n}}
\newcommand{\qq} 	{\boldsymbol{\q}}
\newcommand{\PXn}	{P_{\Xn}}
\newcommand{\PXnU}	{P_{\!\Xn}^{\Cn}}
\newcommand{\PXX}	{\boldsymbol{P}_{\!\boldsymbol{X}}}
\newcommand{\PYn}	{P_{\Yn}}
\newcommand{\Mn}	{\mathrm{M}_n}
\newcommand{\R}		{\mathrm{R}}
\newcommand{\Z}		{{Z}}

\newcommand{\Zn}	{Z_n}
\newcommand{\Rn}	{\R_n}
\newcommand{\pliminf}	{\mathrm{p}\,\text{-}\liminf_{n\to\infty}}
\newcommand{\plimsup} 	{\mathrm{p}\,\text{-}\limsup_{n\to\infty}}
\newcommand{\yn}	{y^n}
\newcommand{\xn}	{x^n}
\newcommand{\Yn}	{Y^n}
\newcommand{\Xn}	{X^n}
\newcommand{\Xbn}	{\bar{X}^n}
\newcommand{\Ss}    {\boldsymbol{s}}
\newcommand{\XX} 	{\boldsymbol{X}}
\newcommand{\YY} 	{\boldsymbol{Y}}
\newcommand{\Iqnsn}	{\imath_{\qn_{\sn\!}}}
\newcommand{\Iqns}	{\imath_{\qn_{s}}}
\newcommand{\IIqs}	{\underline{I}_{\qq^{\Ss}}}

\newcommand{\IIqsup}{\overline{I}_{\qq^{\Ss}}}
\newcommand{\II}	{\underline{I}}

\newcommand{\CM} 	{C_{\qq}}
\newcommand{\Cm} 	{C_{\q}}
\newcommand{\mm} 	{\text{mm}}

\renewcommand{\Pr}	{\mathbb{P}}
\newcommand{\EX}	{\mathbb{E}}
\newcommand{\IND}[1]{\mathds{1}\{#1\}}
\newcommand{\LLR}	{\mathrm{LLR}}
\newcommand{\sign}	{\mathrm{sign}}
\newcommand{\sn}	{{s_n}}

\newtheorem{theorem}{Theorem}

\newtheorem{corollary}{Corollary}[theorem]
\newtheorem{proposition}{Proposition}[theorem]
\newtheorem{definition}{Definition}
\newtheorem{conjecture}{Conjecture}

\newcommand{\comment}[1]{}

\DeclareMathOperator*{\argmax}{argmax}

\begin{document}
\allowdisplaybreaks

\title{Mismatch Capacity Revisited: General Formula\\ and the Csiszár-Narayan Conjecture}

\author{Francesc~Molina, Seyed AmirPouya Moeini, and~Albert~Guill\'en i F\`abregas
\thanks{Francesc Molina is with the Department of Signal Theory and Communications, Universitat Polit\`ecnica de Catalunya -- BarcelonaTech, 08034 Barcelona, Spain (e-mail: francesc.molina@upc.edu).
Seyed AmirPouya Moeini is with the Department of Engineering, University of Cambridge, CB2 1PZ Cambridge, U.K., (email: sam297@cam.ac.uk).
A. Guill\'en i F\`abregas is with the Department of Engineering, University of Cambridge, CB2 1PZ Cambridge, U.K., the Department of Signal Theory and Communications and the Institute of Mathematics (IMTech), Universitat Polit\`ecnica de Catalunya -- BarcelonaTech, 08034 Barcelona, Spain (e-mail: guillen@ieee.org).
}
\thanks{This research was supported by the Spanish Government through MICIU/AEI/10.13039/501100011033 and ERDF/EU under grant PID2025-167766OA-C22, by the Catalan Government under grant 2025 SGR 00902, and by the European Research Council under Grant 101142747.}
}

\date{\today}
%\markboth{Submitted to IEEE Transactions on Information Theory, \today}%
%{Shell \MakeLowercase{\textit{et al.}}: Bare Demo of IEEEtran.cls for Journals}

\maketitle

\begin{abstract}
This paper investigates channel capacity under mismatched maximum metric decoding for arbitrary channel-metric pairs.
For non-negative and bounded metrics, it is shown that the general formula for the mismatch capacity by Somekh-Baruch (2015) can be written equivalently in terms of the limit inferior in probability of the sequence of mismatched tilted information densities.
This simplifies the conceptual understanding of the fundamental communication limit.
For discrete-memoryless channels with product metrics that are, additionally, strictly positive under the channel support, a limit multi-letter capacity expression coinciding with the multi-letter GMI and LM rates is derived, thereby proving the conjecture by Csiszár and Narayan (1995) in this setting. 
\end{abstract}


%%%%%%%%%%%%%%%%%%%%%%%%%%%%%%%%
\newpage
\section{Introduction} \label{sec:Intro}
Maximum likelihood decoding has long been known as the decoder that minimizes the error probability. An implicit assumption in the decoder formulation is the perfect knowledge of the channel transition law at the receiver. In practice, however, receivers rarely have access to the exact channel law and instead rely on mismatched decoding metrics derived from estimates, simplified assumptions, or approximations of the true channel law (see e.g. the examples surveyed in \cite{Foundations}).
The maximum metric mismatch capacity, referred to as mismatch capacity, is the supremum of the rates that can be achieved with vanishing probability of error for a fixed channel and decoding metric. The mismatch capacity is only known in information-spectrum form \cite{AneliaGenFormula}.
In \cite{370120} Csisz\'ar-Narayan conjectured that the mismatch capacity of discrete-memoryless channels with product decoding metrics that are non-negative, bounded and strictly positive under the channel support is given by the limit of a multiletter expression. 
This manuscript first finds an equivalent information-spectrum expression for the mismatch capacity and then proves the Csisz\'ar-Narayan conjecture.

\paragraph*{Paper organization} The remainder of Section \ref{sec:Intro} covers notation, technical survey of relevant literature, and summarizes the  technical contributions of this manuscript. Section \ref{sec:Main} derives a novel general formula for the mismatch capacity, based on an extension of the Verd\'u-Han lemma for mismatched decoding. The case of discrete-memoryless channels and product metrics covering the proof of the Csisz\'ar-Narayan conjecture is shown in Section \ref{sec:CN}. The Appendix shows that the sequence of mismatched tilted information densities is uniformly integrable.

\subsection{Notation}
For random vectors uppercase italic font is used, with superscripts indicating vector dimension and subscripts denoting component indexation, respectively: e.g. $X_i$ denotes the $i$-th element of the $n$-dimensional random vector $\Xn=(X_1, \dots, X_n)$.
$\bar{\mathcal{A}}$ denotes the complement of set $\mathcal{A}$. $|\mathcal{A}|$ denotes the cardinality of set $\mathcal{A}$.
The indicator function is denoted by $\IND{\cdot}$. Probabilities and expectations are denoted by $\Pr[\cdot]$ and $\EX[\cdot]$, respectively.
Natural logarithms are adopted; information measures are in nats.

For any distribution $P$ and any non-negative function $V^n$, $(PV^n)(\yn)={\sum_{\xn}} P(\xn)V^n(\yn|\xn)=\EX[V^n(y^n|\Xn)]$ is used interchangeably for marginalization.
We use boldface notation for sequences; in particular
\begin{itemize}
	\item $\XX=\{\Xn\}_{n\ge1}$ denotes an input process specified by the sequence of input distributions $\PXX=\{\PXn\}_{n\ge1}$.
	\item $\WW=\{\Wn\}_{n\ge1}$ denotes a sequence of channels, where $\Wn$ is an $n$-letter conditional distribution.
	\item $\qq=\{\qn\}_{n\ge1}$ denotes a sequence of non-negative decoding metrics, where $\qn\colon\Xc^n{\times}\Yc^n\to[0,\infty)$ is an $n$-letter function.
	\item $\Ss=\{s_n\}_{n\ge1}$ denotes a sequence of non-negative reals.
\end{itemize}

\begin{definition} \label{Def:plim}
	The limit inferior and the limit superior in probability of a sequence of random variables $\{Z_n\}_{n\ge1}$ are respectively defined by%
	\begin{align} \label{eq:pliminfDef}
		\pliminf Z_n &\triangleq {\sup} \Big\{\alpha\in \RR\colon \limsup_{n\to\infty} \Pr[Z_n\leq\alpha]=0 \Big\}\! 
		\\	\label{eq:plimsupDef}
		\plimsup Z_n &\triangleq {\inf} \Big\{\alpha\in \RR\colon \limsup_{n\to\infty} \Pr[Z_n>\alpha]=0 \Big\}.\!
	\end{align}
\end{definition}

\subsection{Background and Preliminaries} \label{sec:Back}
We consider point-to-point communication over a general channel $\WW$ whose behavior depends on the block length $n$. 
For each $n\ge1$, a message $m$ is selected equiprobably from a set of $\Mn$ messages, encoded into the $n$-length codeword $\xn(m)\in{\Xc^n}$ from the codebook $\Cn\triangleq\{\xn(1),\dots,\xn(\Mn)\}$, and transmitted over channel $\Wn$. The output of the channel is denoted by $\yn\in\Yc^n$. For simplicity, we consider product input/output alphabets, although our formulation naturally extends to arbitrary alphabets as in\cite{887846}. The induced codebook distribution is 
\begin{equation} \label{eq:codebook_distribution}
\PXnU(\xn) \triangleq \sum_{m=1}^{\Mn}\frac1\Mn \IND{\xn = \xn(m)}.
\end{equation}
We study the reliable communication problem, adopting a decoder that operates under a fixed decoding metric $\qq$.
Attention is restricted to the class of deterministic decoders known as maximum metric decoders: deterministic mappings from the output sequence space to the set of messages.
More specifically, upon observing the channel output $\yn$, the decoder selects%
\begin{equation} \label{eq:MM}
	\hat m = \argmax_{1\leq\bar m\leq\Mn} \qn(\xn(\bar m), \yn).%
\end{equation}
In this manuscript, we study two tie-breaking rules: declaring ties as errors and resolving them at random.

When the metric is matched to the channel $\qn =\Wn$, maximum metric decoding coincides with maximum likelihood (ML) decoding.
In this case, the information density for input $\PXn$%
\begin{equation}\label{eq:idensity}
	\imath(\xn,\yn) = \log\frac{\Wn(\yn|\xn)}{\PYn(\yn)} = \log\frac{\Wn(\yn|\xn)}{(\PXn\Wn)(\yn)}%
\end{equation}
is the key magnitude providing the basis for studying error probability and capacity without imposing additional assumptions on $\WW$ such as stationarity, memorylessness, or ergodicity.
In particular, it was first shown by Shannon \cite{ShannonCapacity} that the task of finding a codebook that achieves vanishing probability of error can be bypassed by a random code-ensemble argument, which constitutes the basis of most achievability theorems in information theory. For any $n\ge1$ and codebook size $\Mn\ge1$, there exists a codebook $\Cn$ with error probability bounded by the RCU bound \cite[Th.~16]{5452208}
\begin{equation} \label{eq:RCU}
	\Pe(\Cn) \leq \EX \bigl[ \min\big( 1, (\Mn-1)\Phi_{\Wn}(\Xn, \Yn) \bigr) \bigr]
\end{equation}
where $\Phi_{\Wn}(\xn, \yn) \triangleq \Pr[\Wn(\yn|\Xbn) \geq \Wn(\yn|\xn)]$ is the pairwise error probability for $\xn$ when receiving $\yn$.

Feinstein \cite{feinstein1954} and Verdú and Han \cite{verdu1994general} developed complementary upper and lower bounds that relate the error probability of a codebook $\Cn$ to information density and number of codewords $\Mn$.
Specifically, for $\gamma>0$ Feinstein \cite{feinstein1954} showed that there exists a codebook with $\Mn$ codewords for which 
\begin{equation}  \label{eq:Feinstein}
	\Pe(\Cn) \leq \Pr\biggl[ \frac1n \imath(\Xn, \Yn) \leq \frac1n {\log}\, \Mn +\gamma \biggr] + e^{-n\gamma}
\end{equation}
where the probability is taken under the joint distribution $\PXn\Wn$.
Similarly, Verdú and Han \cite{verdu1994general} showed that the error probability of every codebook with $\Mn$ equiprobable codewords satisfies
\begin{align}\label{eq:VH}
	\Pe(\Cn) &\geq \Pr\biggl[ \frac1n \imath(\Xn, \Yn) \leq \frac1n {\log}\, \Mn -\gamma \biggr] - e^{-n\gamma}
\end{align}
where the probability is taken with respect to $\PXnU\Wn$.

The aforementioned bounds were instrumental to derive the capacity of $\WW$ as the asymptotic behaviour as $n\to\infty$ of the sequences of the lower-tail distributions in \eqref{eq:Feinstein}--\eqref{eq:VH}.
This yields the general formula for the channel capacity \cite[Eq.~(1.4)]{verdu1994general}
\begin{align} \label{eq:C1}
	C(\WW) &= \sup_{\PXX}\, \pliminf \frac1n \imath(\Xn, \Yn) \\ \label{eq:C2}
		   &= \sup_{\PXX}\, \pliminf \frac1n \log \frac{\Wn(\Yn|\Xn)}{\PYn(\Yn)}.
\end{align}

In the mismatched case, the counterpart of the ML decoder is the maximum metric decoder which decides in favour of the codeword with the largest metric $\qn$, as specified in \eqref{eq:MM}. Ganti \textit{et al.} derived in \cite{887846} a Feinstein-type upper bound on the probability of error for a constant-margin decoder.
References \cite{6763080} and \cite{martinez2011saddlepoint} derived RCU-type bounds under maximum metric decoding in terms of the mismatched, tilted information density%
\begin{align} \label{eq:imdensity}
	\Iqnsn(\xn,\yn) &\triangleq \log \frac{\qn_{\sn}(\xn, \yn)}{(\PXn\qn_{\sn})(\yn)}\\%
	&= \log \frac{\qn(\xn, \yn)^{s_n}}{{\sum_{\bar{x}^n}} \PXn(\bar{x}^n) \qn(\bar{x}^n, \yn)^{s_n}}
\end{align}
where $\qn_{\sn}(\xn, \yn) \triangleq \qn(\xn, \yn)^{\sn}$ and $\sn\ge0$, as\vspace{-0.2em}
\begin{align} \label{eq:RCU_Phi}
	\Pe(\Cn) & \leq \EX \bigl[ \min\big( 1, (\Mn-1)\Phi_{\qn}(\Xn, \Yn) \bigr) \bigr]
	\\ \label{eq:RCU_iqns}
			 &\leq \EX \bigl[ \min\big( 1, (\Mn-1) e^{-\Iqnsn(\Xn, \Yn)} \bigr) \bigr].
\end{align}
In this respect, in this work we generalize the inf-information and sup-information rates defined in \cite{verdu1994general} to  arbitrary decoding metrics, by defining the mismatched spectral rates under the mismatched, tilted information density in \eqref{eq:imdensity}, as%
\begin{align}
	\IIqs(\XX; \YY)   &\triangleq \pliminf\ \frac1n \Iqnsn(\Xn, \Yn) \\
	\IIqsup(\XX; \YY) &\triangleq \plimsup \frac1n \Iqnsn(\Xn, \Yn) .
\end{align}

Somek-Baruch \cite[Lemma~1]{AneliaGenFormula} showed that the exact error probability of a given codebook can be expressed as a function of the pairwise error probability $\Phi_{\qn}$ as%
\begin{align} \label{eq:Pe_Phi}
    \Pe(\Cn) &=    \Pr\biggl[ \frac1n {\log} \frac{1}{\Phi_{\qn}(\Xn, \Yn)} < \frac1n {\log}\, \Mn \biggr] \\ \label{eq:VH_Phi}
        	 &\geq \Pr\biggl[ \frac1n {\log} \frac{1}{\Phi_{\qn}(\Xn, \Yn)} \leq \frac1n {\log}\, \Mn -\gamma \biggr]
\end{align}
where the probability is under $\PXnU\Wn$ and the inequality, which
holds for any $\gamma>0$, is a direct consequence of
\eqref{eq:Pe_Phi} and constitutes a Verdú-Han-type lower bound.
These were instrumental in deriving the general formula for the mismatch capacity in terms of the spectral rate associated with the exponent of the pairwise error probability \cite[Th.~1]{AneliaGenFormula}
\begin{equation} \label{eq:CMmm}
	\CM^{\mm}(\WW) = \sup_{\PXX}\, \pliminf \frac1n \log \frac{1}{\Phi_{\qn}(\Xn, \Yn)}.
\end{equation}
Even in the ML decoding case $\qq=\WW$ it is not immediately evident how to recover $\CM^{\mm}(\WW)=C(\WW)$ from \eqref{eq:CMmm}.
$\CM^{\mm}(\WW)$ does not simplify to a single-letter form; not even in the discrete-memoryless case with product metrics.

The case of discrete memoryless channels and product metrics where $\Wn(\yn|\xn) = \prod_{i=1}^n \W(y_i|x_i)$ and $\qn(\xn,\yn)=\prod_{i=1}^n \q(x_i,y_i)$ remains the most studied scenario. Even in this case, single-letter closed-form expressions for the mismatch capacity are only known in a very limited number of setups including the case of binary alphabets \cite[Ex.~6]{370120}.
Achievable rates have been extensively studied through random-coding arguments mainly based on i.i.d. and constant-composition code ensembles, yielding the generalized mutual information (GMI) \cite{kaplan1993ira} and the LM rate \cite{Hui83,340469,CsiszarKorner81graph}, respectively.
Their improved versions through $k$-letter ensembles are, respectively,
\begin{align} \label{eq:Cgmik}
	C^{(k)}_{\text{GMI}} &= \sup_{P_{\!X^k}}\, \sup_{\substack{s\ge0}}\, \frac1k\EX \biggl[ \log \frac{\q^k(X^k, Y^k)^s}{\EX[ \q^k(\bar{X}^k, Y^k)^s ]} \biggr]\\ \label{eq:Clmk}
	C^{(k)}_{\text{LM}}  &= \sup_{P_{\!X^k}}\, \sup_{\substack{s\ge0\\ a^k(\cdot)}} \frac1k \EX \biggl[ \log \frac{\q^k(X^k, Y^k)^se^{a^k(X^k)}}{\EX[ \q^k(\bar{X}^k, Y^k)^s e^{a^k(\bar{X}^k)}] } \biggr]
\end{align}
where $\q^k(x^k, y^k)=\prod_{i=1}^k\q(x_i,y_i)$ and the supremum over input distributions is over $k$-letter distributions $P_{X^k}$. In \eqref{eq:Clmk}, it is assumed that $a^k$ is a $k$-letter function $a^k:\Xc^k\to\RR$.

Csiszár and Narayan established in \cite[Prob.~6]{370120} the following conjecture on the mismatch capacity.
\begin{conjecture}[The Csiszár-Narayan conjecture] \label{def:CN}
	The mismatch capacity for a discrete memoryless channel and product metric pair $(\W, \q)$ satisfying
	\begin{equation}
		\min_{(x, y)\colon \W(y|x) > 0} \q(x, y) >0
	\end{equation}
	is given by
	\begin{equation} 
		C_{\q}^{\emph\mm}(\W) = \sup_{k\ge1}\, C^{(k)}_{\emph{LM}} = \lim_{k \rightarrow \infty} C^{(k)}_{\emph{LM}}.%
	\end{equation}
\end{conjecture}
The conjecture was first established under maximum metric decoding and has been proved for bounded rational metrics under the additional requirement that the error probability vanishes as $o(1/n)$ \cite{8365148}, but remains open in its general form. Analogous conjectures for the constant-margin and stochastic decoders have been established in \cite{molina2026,8365148}.

\subsection{Technical Contributions} \label{sec:Contributions}

We establish a mismatched decoding counterpart of the Verdú-Han lower bound on error probability, expressed in terms of the lower-tail distribution of the mismatched information density in \eqref{eq:imdensity}.
Specifically, for a codebook $\Cn$ with $|\Cn|=\Mn$ codewords distributed as $\PXnU$ we show%
\begin{equation}
	\Pe(\Cn) \geq \Pr\biggl[ \frac1n \Iqnsn(\Xn, \Yn) \leq \frac1n{\log}\, \Mn-\gamma\biggr] - f_n e^{-n\gamma}
\end{equation}
for $s_n\ge0$ and $\gamma>0$, and where probability is under $\PXnU\Wn$. In the above expression, the sequence $f_n \geq 0$ captures the coupling between the channel and the decoding metric.
 We show that this key quantity grows sub-exponentially with the block length $n$ provided that the sequence $s_n$ is chosen conveniently. For such a choice, we have that%
\begin{equation}
	\Pe(\Cn) \geq \Pr\biggl[ \frac1n \Iqnsn(\Xn, \Yn) \leq \frac1n{\log}\, \Mn-\gamma\biggr] - 2e^{-n\gamma}
	\label{eq:vhmismatch}
\end{equation}
which complements \eqref{eq:VH} by including mismatched decoding metrics.
In the matched case, this yields a weaker version of the Verdú-Han lower bound although the two are asymptotically equivalent.

Using \eqref{eq:vhmismatch} and relying on information-spectrum tools \cite{verdu1994general, HanInfoSpec}, we show the following general formula for the capacity of channel $\WW$ under  metric $\qq$%
 \begin{equation}
     \CM^{\mm}(\WW) = \sup_{\PXX}\, \sup_{\Ss} \IIqs(\XX; \YY).
 \end{equation}
This formula enables a direct comparison with the Verdú-Han general capacity formula \eqref{eq:C2} since it is expressed as a function of an information density, thereby identifying the sought information measure.
Moreover, it is more amenable to analytical manipulation, making explicit the information content  in $\Phi_{\qn}$ by characterizing the capacity through the asymptotic lower-tail behavior of the mismatched information density defined in \eqref{eq:imdensity}.
This characterization allows us to show, for discrete-memoryless channels with product metrics, the identity%
\begin{equation} 
	C_{\q}^{\mm}(\W) = \lim_{k \rightarrow \infty} C^{(k)}_{\text{LM}} = \lim_{k \rightarrow \infty} C^{(k)}_{\text{GMI}}
\end{equation}
thus proving the Csisz\'ar-Narayan conjecture, further adding the multi-letter GMI as in \cite{8365148,molina2026}.

%%%%%%%%%%%%%%%%%%%%%%%%%%
\section{Error Probability and Capacity} \label{sec:Main}
In this section, we derive a lower bound to the probability of error under MM decoding, similar in spirit to the Verd\'u-Han bound \cite{verdu1994general, HanInfoSpec}. 
Conditional on the received channel output sequence $\yn$, the decoder decides in favor of the codeword with the largest metric as in \eqref{eq:MM}.
Let%
\begin{equation}
    \mathcal{D}_m \triangleq \Big\{ \yn\colon \qn(\xn(m), \yn) > \max_{\bar{m}\neq m} \qn(\xn(\bar{m}), \yn) \Big\}
\end{equation}
denote the decoding region associated with message $m$; inequality is strict since we treat ties as errors.
Since ties are broken as errors, the decoding regions do not define a partition of the output sequence space $\Yc^n$.
Therefore, $\hat{m} = m$ if and only if $\yn\in\mathcal{D}_m$, for which the probability of correct decoding is%
\begin{equation}
    \Pc(\Cn) = \sum_{m=1}^{\Mn} \sum_{\yn\in\mathcal{D}_m} \frac{1}{\Mn} \Wn(\yn|\xn(m)).%
\end{equation}

\subsection{Bounds on the Probability of Error}
\begin{theorem} \label{Th:Pe}
    Consider a channel $\WW$ and a decoding metric $\qq$. Then, the following holds for every block length $n\ge1$ and $s_n\ge0$:%

	(Upper bound)
	There exists a codebook $\Cn$ with $|\Cn|=\Mn$ codewords such that
	\begin{equation} \label{eq:Pe_upbound}
		\Pe(\Cn) \leq \Pr\biggl[ \frac1n \Iqnsn(\Xn, \Yn) \leq \frac1n {\log}\, \Mn + \gamma \biggr] + e^{-n\gamma}
	\end{equation}
	where $(\Xn, \Yn) \thicksim \PXn \Wn$ and $\PXn$ is an arbitrary random coding distribution.
	
	(Lower bound)	
	The error probability of every codebook $\Cn$ with $\Mn$ equiprobable codewords satisfies
	\begin{equation} \label{eq:Pe_lobound}
		\Pe(\Cn) \geq \Pr\biggl[ \frac1n \Iqnsn(\Xn, \Yn) \leq \frac1n {\log}\, \Mn - \gamma \biggr] - f_ne^{-n\gamma}
	\end{equation}
	where $(\Xn, \Yn) \thicksim \PXnU \Wn$, $\PXnU$ is the equiprobable distribution over the codebook support defined in \eqref{eq:codebook_distribution}, and
	\begin{equation} \label{eq:fn}
		f_n \triangleq 1 + \max_{\substack{1\leq m \leq \Mn\\ \yn \in \mathcal{D}_m}} \sum_{\bar{m}\neq m} \left( \frac{\qn(\xn(\bar{m}), \yn)}{\qn(\xn(m), \yn)} \right)^{s_n}.
	\end{equation}
\end{theorem}
\begin{proof}~\\	
	{\emph{(Upper bound)}} It follows directly from \cite{887846} or \cite[Sec.~2.6.4]{Foundations}.
	
    {\emph{(Lower bound)}}
    Define%
    \begin{equation} \label{eq:Zm}
        \Z_m \triangleq \frac1n \log \frac{\qn_{\sn}(\xn(m), \yn)}{(\PXnU \qn_{\sn})(\yn)}.
    \end{equation}  
    Then write probability of correct decoding as
    \begin{align} \begin{aligned} \label{eq:VH_Pc1} 
        \Pc(\Cn) &= \sum_{m=1}^{\Mn} \sum_{\yn\in\mathcal{D}_m} \frac1\Mn \Wn(\yn|\xn(m)) \IND{ \Z_m \leq \xi}\\%
        &+ \sum_{m=1}^{\Mn} \sum_{\yn\in\mathcal{D}_m} \frac1\Mn \Wn(\yn|\xn(m)) \IND{ \Z_m > \xi}.
    \end{aligned}\end{align}
    We next analyze each term separately.

    For the first term, we write%
    \begin{align}
        \IND{\Z_m \leq \xi} &= \IND{e^{n\Z_m} \leq e^{n\xi}} \\
        &= \mathds{1}\Bigg\{ \frac{\qn_{\sn}(\xn(m), \yn)}{(\PXnU \qn_{\sn})(\yn)} \leq e^{n\xi}\Bigg\} \\
        &= \mathds{1}\Bigg\{ \frac{\qn(\xn(m), \yn)^{s_n}}{{\sum_{\bar{m}=1}^{\Mn}} \qn(\xn(\bar{m}), \yn)^{s_n}} \leq \frac{e^{n\xi}}{\Mn} \Bigg\} \\
        &\leq \frac{e^{n\xi}}{\Mn} \cdot \sum_{\bar{m}=1}^{\Mn} \biggr( \frac{\qn(\xn(\bar{m}), \yn)}{\qn(\xn(m), \yn)}\biggr)^{s_n}.
    \end{align}
    Restricted to all $\yn\in\mathcal{D}_m$, the former is upper bounded as%
    \begin{align}
        \IND{\Z_m \leq \xi} &\leq \frac{e^{n\xi}}{\Mn} \cdot \sum_{\bar{m}=1}^{\Mn} \biggr( \frac{\qn(\xn(\bar{m}), \yn)}{\qn(\xn(m), \yn)}\biggr)^{s_n} \\
        & \leq \frac{e^{n\xi}}{\Mn} \cdot f_n.
    \end{align}
    Substituting this into \eqref{eq:VH_Pc1}, the first term reads    
    \begin{align}
    	 \sum_{m=1}^{\Mn} \sum_{\yn\in\mathcal{D}_m} \frac1\Mn \Wn(\yn|\xn(m)) \IND{ \Z_m \leq \xi} 
    	&\leq  \sum_{m=1}^{\Mn} \sum_{\yn\in\mathcal{D}_m} \frac1\Mn \Wn(\yn|\xn(m)) \cdot \frac{e^{n\xi}}{\Mn} \cdot f_n \\
    	&\leq \sum_{m=1}^{\Mn} \sum_{\yn} \frac1\Mn \Wn(\yn|\xn(m)) \cdot \frac{e^{n\xi}}{\Mn} \cdot f_n\\
    	&= \frac{e^{n\xi}}{\Mn} \cdot f_n.
    \end{align}

 	The second term is more standard, and we write
    \begin{align}
         \sum_{m=1}^{\Mn} \sum_{\yn\in\mathcal{D}_m} \frac{1}{\Mn} \Wn(\yn|\xn(m)) \IND{ \Z_m > \xi} 
        &\leq  \sum_{m=1}^{\Mn} \sum_{\yn} \frac{1}{\Mn} \Wn(\yn|\xn(m)) \IND{ \Z_m > \xi} \\
        &=  \Pr\biggl[ \frac1n \log \frac{\qn_{\sn}(\Xn, \Yn)}{(\PXnU \qn_{\sn})(\Yn)} > \xi \biggr]
    \end{align}
    where probability is taken with respect to $\PXnU\Wn$.

    Grouping both terms, we finally have
    \begin{equation}
        \Pc(\Cn) \leq \Pr\biggl[ \frac1n \log \frac{\qn_{\sn}(\Xn, \Yn)}{(\PXnU \qn_{\sn})(\Yn)} > \xi \biggr] + \frac{e^{n\xi}}{\Mn} \cdot f_n.
    \end{equation}
    The claim follows by writing $\Pe(\Cn) = 1-\Pc(\Cn)$ and choosing $\xi = \frac1n{\log}\,\Mn-\gamma$.
    This concludes the proof.
\end{proof}

The following consequences of Theorem \ref{Th:Pe} are the key to proving our main results.
\begin{corollary} \label{Cor:fn1}
    If the sequence $\Ss$ is chosen such that  $\limsup_{n\to\infty} f_n e^{-n\gamma}=0$, we have that
    \begin{equation}
        \limsup_{n\to\infty}\Pe(\Cn) \leq \limsup_{n\to\infty} \Pr\biggl[ \frac1n \Iqnsn(\Xn, \Yn) \leq \frac1n{\log}\,\Mn - \gamma \biggr].
    \end{equation}
\end{corollary}
\begin{proof}
    Define the log-likelihood ratio (LLR) between the metrics associated with distinct codewords $m$ and $\bar{m}$, as%
    \begin{equation}
    	\LLR_n(m, \bar{m}, \yn) \triangleq \log \frac{\qn(\xn(\bar{m}), \yn)}{\qn(\xn(m), \yn)}
    \end{equation}
    and 
    \begin{equation}
		\LLR_n^{\text{max}} \triangleq  \max_{\substack{1\leq m \leq \Mn\\ \yn \in \mathcal{D}_m}} \max_{\bar m\neq m}\ \LLR_n(m, \bar{m}, \yn).
	\end{equation}
	Since $\yn\in \mathcal{D}_m$ and ties are declared as errors, we have that $\LLR_n^{\text{max}}<0$.
    Then, from the definition of $f_n$ in \eqref{eq:fn}, we have
    \begin{align} 
    	f_n &= 1 + \max_{\substack{1\leq m \leq \Mn\\ \yn \in \mathcal{D}_m}} \sum_{\bar{m}\neq m} e^{s_n \LLR_n(m, \bar{m}, \yn)} \\
    		&\leq 1+ (\Mn-1)e^{s_n\LLR_n^{\text{max}}} \\
    		&\leq 1+ e^{n\Rn + s_n\LLR_n^{\text{max}}}.
    \end{align}
    
    Choosing $\Ss$ such that%
    \begin{equation}
    	\limsup_{n\to\infty} \frac{n\Rn + s_n \LLR_n^{\text{max}}}{n} = 0%
    \end{equation}
    we immediately have $\limsup_{n\to\infty} f_n e^{-n\gamma} \leq 0$ irrespectively of $\gamma>0$. This concludes the proof.
\end{proof}

The following corollary strengthens Corollary \ref{Cor:fn1} and yields a lower bound reminiscent of the Verdú-Han's \eqref{eq:VH}, except for a factor $2$ that weakens the bound for finite $n$ but is irrelevant as $n\to\infty$.
\begin{corollary} \label{Cor:fn2}
    Let $\mathcal{S}_n\triangleq \{s_n \ge0 \colon n\Rn+s_n\LLR_n^{\emph{max}}\leq 0\}$. Therefore, for any $s_n\in\mathcal{S}_n$ and $\gamma>0$ we have%
    \begin{equation}
        \Pe(\Cn) \geq \Pr\biggl[ \frac1n \Iqnsn(\Xn, \Yn) \leq \frac1n {\log}\, \Mn - \gamma \biggr] - 2 e^{-n\gamma}.
        \label{eq:vh-generalization}
    \end{equation}
\end{corollary}
\begin{proof}
    Choose $s_n\colon s_n \geq n\Rn/|\text{LLR}_n^{\text{max}}|$ for $n\ge1$ and recall that $\text{LLR}_n^{\text{max}} <0$. Then, the claim follows as
    \begin{align}
        f_n &\leq 1+ e^{n\Rn+s_n \text{LLR}_n^{\text{max}}} \\
        &\leq 1+e^{n\Rn+\frac{n\Rn}{|\text{LLR}_n^{\text{max}}|} \text{LLR}_n^{\text{max}}} \\
        & = 1 + e^{n\Rn + n\Rn\cdot\,\sign(\text{LLR}_n^{\text{max}})}\\
        &= 2.
    \end{align}
    This completes the proof.
\end{proof}

\subsection{Mismatch Capacity}
\begin{theorem}\label{Th:CM}
	Consider a channel $\WW$ and a decoding metric $\qq$. 
	The mismatch capacity is%
	\begin{equation}  \label{eq:CM_stat}
		\CM^{\emph{\mm}}(\WW) = \sup_{\PXX}\, \sup_{\Ss} \IIqs(\XX; \YY)
	\end{equation}
	where the suprema are taken first over all sequences of non-negative real numbers $\Ss$ and then over all sequences of input probability distributions $\PXX$.
    
    More specifically, the following statements hold:
    \begin{itemize}[leftmargin=*]
    \item(Achievability) For every rate
    \begin{equation} \label{eq:CM_Ach}
    	\R < \sup_{\PXX}\, \sup_{\Ss} \IIqs(\XX; \YY)
    \end{equation}
    there exists a sequence of codes $\{\Cn\}_{n\ge1}$ with $|\Cn|=\Mn$ equiprobable codewords,
    \begin{equation}
        \liminf_{n\to\infty} \frac1n {\log}\,\Mn \geq \R
    \end{equation}
    and achieving $\limsup_{n\to\infty}\Pe(\Cn) =0$.
    
    \item(Converse) Every sequence of codes $\{\Cn\}_{n\ge1}$ with $|\Cn|=\Mn$ equiprobable codewords and%
    \begin{equation}
    	\liminf_{n\to\infty} \frac1n {\log}\, \Mn >\sup_{\PXX}\, \sup_{\Ss} \IIqs(\XX; \YY)
    \end{equation}
    satisfies $\limsup_{n\to\infty} \Pe(\Cn)>0$.
    \end{itemize}
\end{theorem}
\begin{proof}
    \emph{(Achievability)}
	Fix $0\leq \R < \IIqs(\XX; \YY)$ and choose $\gamma>0$ such that $\R' \triangleq \IIqs(\XX; \YY) - 2\gamma \ge \R$. Define the sequence of codebook sizes $\Mn = \lfloor{e^{n\R'}} \rfloor$ for $n\ge1$ approaching $\R'$ from below: $\frac1n {\log}\, \Mn \leq \R'$. By the upper bound in Theorem \ref{Th:Pe}, there exists a codebook $\Cn$ with $|\Cn|=\Mn$ codewords and error probability bounded as%
	\begin{align} 
		\Pe(\Cn) &\leq \Pr \biggl[ \frac1n \Iqnsn(\Xn,\Yn) \leq \frac1n {\log}\, \Mn + \gamma \biggr] + e^{-n\gamma}\\
		& \leq \Pr\biggl[ \frac1n \Iqnsn(\Xn,\Yn) \leq \IIqs(\XX; \YY) - \gamma \biggr] \! + e^{-n\gamma} .
	\end{align}
	Taking $\limsup_{n\to\infty}$ on both sides we get
	\begin{equation}
		\limsup_{n\to\infty}\, \Pr \biggl[ \frac1n\Iqnsn(\Xn,\Yn) \leq \IIqs(\XX; \YY) - \gamma \biggr] =0,
	\end{equation}
	which follows from the fact that the right-hand side of the inequality is strictly below the limit inferior in probability, as defined in \eqref{eq:pliminfDef}. Consequently, $\limsup_{n\to\infty} \Pe(\Cn)=0$.
	
	Since $\gamma>0$ can be chosen arbitrarily small, every rate $\R<\IIqs(\XX;\YY)$ is achievable with vanishing error probability.
	The achievability claim in \eqref{eq:CM_Ach} is proved by optimizing over $\PXX$ and $\Ss$. We conclude 
	\begin{equation}
		\CM^{\mm}(\WW) > \sup_{\PXX}\, \sup_{\Ss} \IIqs(\XX;\YY).
	\end{equation}
	
    \emph{(Converse)}
    Fix $\gamma>0$ and consider a sequence $\{\Cn\}_{n\ge1}$ with $\limsup_{n\to\infty} \Pe(\Cn)=0$ such that
    \begin{align}
    	\liminf_{n\to\infty} \frac1n{\log}\,\Mn > \sup_{\PXX}\, \sup_{\Ss}\IIqs(\XX; \YY) + 3\gamma.
    \end{align}
    It follows from the definition of the limit that for some $n_0>0$ and $n>n_0$
    \begin{align}
    	\frac1n{\log}\,\Mn > \sup_{\PXX}\, \sup_{\Ss} \IIqs(\XX; \YY) + 2\gamma.
    \end{align}
    Then, using the lower bound in Corollary \ref{Cor:fn2}, we have for $n>n_0$ and $s_n\in\mathcal{S}_n$ defined in the same corollary that%
    \begin{align}
    	\Pe(\Cn) &\geq \Pr \biggl[ \frac1n \Iqnsn(\Xn,\Yn) \leq \sup_{\PXX}\,\sup_{\Ss} \IIqs(\XX; \YY) + \gamma \biggr] - 2e^{-n\gamma}.
    \end{align} 
    After taking $\limsup_{n\to\infty}$ on both sides we have
    \begin{align}
    	\limsup_{n\to\infty} \Pe(\Cn) &\geq \limsup_{n\to\infty} \Pr \biggl[ \frac1n \Iqnsn(\Xn,\Yn) \leq \sup_{\PXX}\,\sup_{\Ss} \IIqs(\XX; \YY) + \gamma \biggr].
    \end{align}
    From the definition of the limit inferior in probability in \eqref{eq:pliminfDef}, the right-hand side cannot vanish since
    \begin{equation}
    	\sup_{\PXX}\,\sup_{\Ss} \IIqs(\XX; \YY) + \gamma > \pliminf \frac1n \Iqnsn(\Xn, \Yn)%
    \end{equation}
    holds for all $\gamma>0$ and every $\PXX$ and $\Ss$.
    We conclude $\limsup_{n\to\infty} \Pe(\Cn) > 0$, which contradicts the initial assumption.    
    The converse follows since $\gamma>0$ was arbitrary.
    Hence, no sequence of codebooks with asymptotic rate exceeding
    $\sup_{\PXX} \sup_{\Ss} \IIqs(\XX;\YY)$ can have vanishing error probability. Hence,
    \begin{equation}
    	\CM^{\mm}(\WW) < \sup_{\PXX}\, \sup_{\Ss} \IIqs(\XX; \YY).
    \end{equation}
    The capacity statement in \eqref{eq:CM_stat} follows from noting that both achievability and converse bound coincide.
\end{proof}

\newpage
The following properties hold:
\begin{enumerate}
	\item $\sup_{\Ss} \IIqs(\XX; \YY) \leq \II(\XX;\YY)$ for every input process, with $\II(\XX;\YY)$ the inf-information rate defined in \cite{verdu1994general}.
	\item $\sup_{\Ss} \IIqs(\XX; \YY) \ge0$ for every input process.
	\item Strong converse holds if and only if%
	\begin{equation}
		\sup_{\PXX}\, \sup_{\Ss}\, \IIqs(\XX; \YY) = \sup_{\PXX}\, \sup_{\Ss}\, \IIqsup(\XX; \YY) .
	\end{equation}
	\item The mismatch capacity for a decoder that breaks ties at random remains $\CM^{\mm}(\WW)$.
	As noted in \cite[Eq.~(15)]{6763080}, the error probabilities for a given codebook under the two tie-breaking rules satisfy
	\begin{equation}
		\frac12 \Pe(\Cn) \leq \Pe^{\text{rnd}}(\Cn) \leq \Pe(\Cn)
	\end{equation}
	where $\Pe^{\text{rnd}}(\Cn)$ denotes the error probability of codebook $\Cn$ under random tie-breaking.
	An immediate consequence of this sandwich bound is that the achievability and converse capacity results are unaffected by the choice of tie-breaking rule.
\end{enumerate}

\subsection{Discussion}
The capacity expression proved in Theorem \ref{Th:CM} recovers general channel capacity formula given in \eqref{eq:C2} established by Verdú-Han \cite{verdu1994general} by simply letting $\qq=\WW$. In addition, the capacity expression in Theorem \ref{Th:CM} coincides with \cite[Th.~1]{AneliaGenFormula}:
\begin{align}
	\CM^{\mm}(\WW) &= \sup_{\PXX}\, \pliminf \frac1n \log \frac{1}{\Phi_{\qn}(\Xn, \Yn)} \\
	 			   &= \sup_{\PXX}\, \sup_{\Ss}\, \pliminf \frac1n \Iqnsn(\Xn, \Yn) .
\end{align}
It is however unknown how to obtain one from the other. In fact, by applying Markov's inequality over $\Phi_{\qn}$ aided by the tilting $s_n\ge0$, we have the pointwise bound
\begin{equation}
	\frac1n \Iqnsn(\xn, \yn) \leq \frac1n \log \frac{1}{\Phi_{\qn}(\xn, \yn)}
\end{equation}
valid for every $n\ge1$. Hence, the following bound also holds for every input $\PXX$ and sequence $\Ss$
\begin{align}
	\IIqs(\XX, \YY) \leq \pliminf \frac1n \log \frac{1}{\Phi_{\qn}(\Xn, \Yn)}.
\end{align}
The corresponding lower bound is not necessarily true for every $\PXX$ and $\Ss$, but holds upon taking the respective supremum. 

It is important to observe that Somek-Baruch's mismatch capacity formula \eqref{eq:CMmm} is valid even if non-negative metrics have infinite values.
While this is not stated in \cite{AneliaGenFormula}, the capacity theorem therein applies without any substantive modification of the proof. Instead, the general formula in Theorem \ref{Th:CM} assumes non-negative and bounded metrics. Only in this case the application of Markov's inequality to Somek-Baruch's capacity formula turns out to be tight after supremizing over $\PXX$ and $\Ss$.

%%%%%%%%%%%%%%%%%%%%%%%%%%%%%
\section{The Csiszár-Narayan Conjecture} \label{sec:CN}
We now study one of the most relevant cases for practical situations in which both the $n$-letter channel and metric share a product structure. This corresponds to discrete-memoryless channels and product metrics where $\Wn(\yn|\xn) = \prod_{i=1}^n \W(y_i|x_i)$ and $\qn(\xn,\yn)=\prod_{i=1}^n \q(x_i,y_i)$ driven by the single-letter functions $\W$ and $\q$, respectively.
Inspired by the Csiszár-Narayan conjecture, we also focus on the case where the non-negative, bounded metric $\q$ is strictly positive over the channel support, that is%
\begin{equation} \label{eq:CN_cond}
	\min_{x,y\colon \W(y|x)>0}\ \q(x,y) >0.%
\end{equation}

These assumptions ensure the uniform integrability of the sequence of normalized mismatched information densities, enabling us to upper-bound the limit inferior in probability by the limit inferior of the corresponding sequence of expectations:
\begin{align}
	 \IIqs(\XX; \YY) &\leq \liminf_{n\to\infty} \frac1n \EX [\Iqnsn(\Xn, \Yn) ] \\
	 				 &=    \liminf_{n\to\infty} \frac1n \EX\biggl[ \log \frac{\qn_{\sn}(\Xn, \Yn)}{(\PXn \qn_{\sn})(\Yn)} \biggr].
\end{align}
This property also appears in \cite{molina2026} and its proof is reproduced in Appendix \ref{App:UI} for the sake of completeness and readability.
This key property strengthens the relevance of information-spectrum, as it reveals a close connection between spectral characterization of capacity and their multi-letter constructions.

This yields the following theorem on the mismatch capacity, which for consistency with the discrete-memoryless case with product metrics, we denote simply as $\Cm^{\mm}(\W)$.
\begin{theorem}
	For a channel-metric pair $(\W, \q)$ satisfying the condition \eqref{eq:CN_cond}, the mismatch capacity is%
	\begin{align}
		\Cm^{\emph\mm}(\W) &= \sup_{n\ge1}\, C_{\emph{LM}}^{(n)}  \\
						   &= \sup_{n\ge1}\, C_{\emph{GMI}}^{(n)} \\
		&= \sup_{n\ge1}\, \sup_{\PXn}\, \sup_{s\geq0}\, \frac1n \EX\biggl[ \log \frac{\qn_s(\Xn, \Yn)}{(\PXn \qn_s)(\Yn)} \biggr]
	\end{align}
	where the input-optimized $n$-letter GMI and LM rates are defined in \eqref{eq:Cgmik}--\eqref{eq:Clmk}. 
\end{theorem}
\begin{proof} The following holds:
	\begin{align} \label{eq:proof_CN1}
		\Cm^{\mm}(\W) &\leq \sup_{\PXX}\, \sup_{\Ss}\, \liminf_{n\to\infty} \frac1n \EX [\Iqnsn(\Xn, \Yn) ] \\ \label{eq:proof_CN2}
		&\leq \liminf_{n\to\infty}\, \sup_{\PXn}\, \sup_{\sn\ge0}\, \frac1n \EX [\Iqnsn(\Xn, \Yn) ] \\ \label{eq:proof_CN3}
		&= \liminf_{n\to\infty}\, \sup_{\PXn}\, \sup_{s\ge0}\, \frac1n \EX [\Iqns(\Xn, \Yn) ] \\ \label{eq:proof_CN4}
		&\leq \sup_{n\ge1}\, \sup_{\PXn}\, \sup_{s\ge0}\, \frac1n \EX [\Iqns(\Xn, \Yn) ].
	\end{align}
	\eqref{eq:proof_CN2} follows from upper-bounding each term of the sequence indexed by $n$ by the supremum over all $\PXn$ and $\sn\ge0$.
	\eqref{eq:proof_CN3} is a direct consequence of supremizing over a scalar.
	\eqref{eq:proof_CN4} upper-bounds the limit inferior by the supremum over $n\ge1$.
	Note that the right-hand side of \eqref{eq:proof_CN4} is, in fact, the input-optimized $n$-letter GMI rate defined in \eqref{eq:Cgmik}. We then have:
	\begin{equation}
		\Cm^{\mm}(\W) \leq \sup_{n\ge1}\, C_{\text{GMI}}^{(n)}.
	\end{equation}
	The corresponding achievability result provides a matching lower bound.
	The proof is completed by observing that the same argument applies to the input-optimized $n$-letter LM rate.
\end{proof}

\begin{proposition} The supremum over $n\ge1$ in the mismatch capacity expression can be replaced by a limit, that is%
	\begin{equation}
		\Cm^{\emph\mm}(\W) = \lim_{n\to\infty} C_{\emph{LM}}^{(n)} = \lim_{n\to\infty} C_{\emph{GMI}}^{(n)}\ .
	\end{equation}
\end{proposition}
\begin{proof}
	For a fixed $s\ge0$, define%
	\begin{equation}
		I_s^{(n)} \triangleq \sup_{\PXn} \EX [\Iqns(\Xn, \Yn) ].%
	\end{equation}
	The proof relies on the superadditivity of the sequence $\{I_s^{(n)}\}_{n\ge1}$. We have $I_s^{(n+m)} \geq I_s^{(n)} + I_s^{(m)}$ for $n\ge1$ and $m\ge1$; equality holds for product distributions of lengths $m$ and $n$, respectively.
	Consequently%
	\begin{equation}
		\sup_{n\ge1} \frac1n I_s^{(n)} = \lim_{n\to\infty} \frac1n I_s^{(n)}.%
	\end{equation}
	The claim follows after optimizing over $s\ge0$. Since the limit exists and coincides with the supremum, we have
	\begin{align}
		\sup_{s\ge0}\, \sup_{n\ge1} \frac1n I_s^{(n)} &= \sup_{s\ge0}\, \liminf_{n\to\infty} \frac1n I_s^{(n)} \\
		&\leq \liminf_{n\to\infty}\, \sup_{s\ge0} \frac1n I_s^{(n)} \\
		&\leq \limsup_{n\to\infty}\, \sup_{s\ge0} \frac1n I_s^{(n)} \\
		&\leq \sup_{n\ge1}\, \sup_{s\ge0} \frac1n I_s^{(n)}.
	\end{align}
	The proof concludes by identifying the resulting term as the input-optimized $n$-letter GMI rate.
\end{proof}

\section*{Acknowledgment}

We used GPT-6.1 (OpenAI) and Claude Opus 5.4 (Anthropic) in order to relax the $o(1/n)$ restriction to the error probability in \cite{8365148} for DMCs with product rational metrics. These led to a proof of the conjecture for channels/metrics with positive entries that we were unable to understand.
From the proof, we remarked the use of a sequence of real numbers $s_n$ instead of a fixed $s>0$ and that the error probability event was split in several terms, each of which bounded independently. This was done on 9 October 2026. The structure of the AI proof, and our recent work \cite{molina2026}, helped us to derive the generalization to the mismatched decoding setting of the Verdú-Han lower bound for maximum metric decoding in Theorem \ref{Th:Pe}, the general formula for the mismatch capacity and the proof of the conjecture based on the concentration property given by uniform integrability. On 15 December 2026, Jonathan Scarlett alerted us that G\"okhan Mergen had posted on 13 December 2026 an AI agent generated proof of the conjecture for positive channels/metrics and binary-input channels, which we had already found with AI in October 2026.

\appendices
\section{} \label{App:UI}
We prove in this section that, for a uniformly integrable sequence of random variables $\{Z_n\}_{n\ge1}$,%
\begin{equation}
	\pliminf \Zn \leq \liminf_{n\to\infty} \EX[\Zn].%
\end{equation}

From a broader context, this property was already known for $Z_n\ge0$, as proved in \cite[Cor.~2]{AneliaGenFormula}. The proof herein extends this result to potentially negative random variables by accounting for an additional term whose contribution vanishes as $n\to\infty$ under uniform integrability.
In this respect, our proof makes this extension explicit by first revisiting the argument in \cite[Cor.~2]{AneliaGenFormula} and then generalizing it.

Let $Z_n\ge0$ and $\alpha\triangleq \pliminf \Zn-\delta$ for $\delta>0$.
We have
\begin{align}
	\EX[\Zn] &= \EX[\Zn \IND{\Zn> \alpha}] + \EX[\Zn \IND{\Zn\le \alpha}] \\
	&\geq \EX[\Zn \IND{\Zn> \alpha}] \\
	&\geq \alpha \Pr[\Zn > \alpha].
\end{align}
The claim follows immediately by taking $\liminf_{n\to\infty}$ on both sides and noting that $\Pr[\Zn> \alpha]\to 1$ for any $\delta>0$.

Our proof extends the former arguments to uniformly integrable $\{\Zn\}_{n\ge1}$.
The starting point of our analysis is the same decomposition% 
\begin{align}
	\EX[\Zn] &= \EX[\Zn \IND{\Zn> \alpha}] + \EX[\Zn \IND{\Zn\le \alpha}] \\
	&\geq \alpha \Pr[\Zn > \alpha] - \EX[|\Zn| \IND{\Zn\le \alpha}].
\end{align}
Taking $\liminf_{n\to\infty}$ on both sides, $\Pr[\Zn> \alpha]\to 1$ and% 
\begin{align} \label{Prop:Exp:P1}
	\liminf_{n\to\infty} \EX[\Zn] &\geq \alpha - \limsup_{n\to\infty}\EX[|\Zn| \IND{\Zn\leq \alpha}].
\end{align}
The second term can be made arbitrarily small. 
Specifically, by splitting the term over $\{|\Zn|<K\}$ and  $\{|\Zn|\ge K\}$ \cite[Ch.~13]{williams1991probability}%
\begin{align}
	\EX[|\Zn| \IND{\Zn\le \alpha}] &= \EX[|\Zn| \IND{\Zn\le\alpha, |\Zn|< K}] + \EX[|\Zn|\IND{\Zn\le \alpha, |\Zn|\ge K}] \\
	&\leq K \Pr[ \Zn\le\alpha] + \EX[|\Zn| \IND{|\Zn|\ge K}]. 
\end{align}
Taking $\limsup_{n\to\infty}$ on both sides, using $\Pr[ \Zn\le\alpha]\to 0$ and the uniform integrability of $\{\Zn\}_{n\ge1}$, we have%
\begin{align}
	\limsup_{n\to\infty}\EX[|\Zn| \IND{\Zn\le \alpha}] &\leq  \epsilon
	\label{eq:uni_int}
\end{align}
for any $\epsilon>0$. Hence, substituting it into \eqref{Prop:Exp:P1}, recovering the definition of $\alpha$, and noting that both $\delta>0$ and $\epsilon>0$ are arbitrary, we conclude that%
\begin{align}
	\liminf_{n\to\infty} \EX[\Zn] &\geq \pliminf \Zn.
\end{align}
This concludes the proof.

\newpage
\bibliographystyle{IEEEtran}
\bibliography{finalreport}
\end{document}